\documentclass[aps,prl,reprint,amsmath,amssymb,longbibliography,nofootinbib,nobibnotes]{revtex4-2}
\usepackage[T1]{fontenc}
\usepackage[british]{babel}
\usepackage{lmodern,microtype,amsthm,graphicx,xcolor}
\usepackage[colorlinks=true,linkcolor=blue!45!black,citecolor=blue!45!black,urlcolor=blue!45!black]{hyperref}

\DeclareMathOperator{\Tr}{Tr}

\newtheorem{theorem}{Theorem}
\newtheorem{proposition}{Proposition}

\usepackage{graphicx}
\usepackage{csquotes}

\begin{document}
%
\title{Correlation without causation: quantum state spaces from Bayesian retrodiction}
\author{Jacopo Surace}
\email[Corresponding author: ]{jacopo.surace@gmail.com}
\affiliation{Aix-Marseille University, CNRS, LIS, Marseille, France}

\begin{abstract}
The joint distribution of two classical variables does not determine their causal structure: either variable can influence the other, or a common source can generate both. We study which general probabilistic theories retain this freedom when their states are the mediator of the correlations and every experiment has a physical reverse obeying Bayes' rule. We show that these causally agnostic theories must have Jordan state spaces and allow every positive measurement. Additionally imposing local tomography leaves us with only the state spaces of complex quantum theory. The motto \enquote{correlation is not causation}, a familiar feature of classical inference, thus can be used as a principle for constraining the geometry of physical states.
\end{abstract}

\maketitle

Why are two classical variables, $a$ and $b$, correlated? Did $a$ influence $b$, did $b$ influence $a$, or did a common source generate both? Their joint probability table, $p(a,b)$, classically does not give us an answer: correlation does not imply causation. Indeed, in order to do inference one does not actually need the answer. Bayes' rule, $\mbox{$p_a\,p(b\mid a)=q_b\,p(a\mid b)$}$, turns the prediction of $b$ from $a$ into the retrodiction of $a$ from $b$ using only the joint probability table\footnote{Here $\vec p=(p_a)_a$ and $\vec q=(q_b)_b$ are the distributions of the two variables}~\cite{Leifer2006,CoeckeSpekkens,LeiferSpekkens}.

How do two variables become correlated? In any physical model, some system mediates between them. When $a$ influences $b$, a preparation leaves the system in a state selected by $a$, and a measurement device acts on the state and returns $b$. In this picture we have one state for each $a$ and one effect for each $b$. For $b$ to influence $a$ with the same probability table, the roles must be exchanged to have one state for each $b$, one effect for each $a$. Bayes' rule specifies the probabilities of this reverse experiment, while the system's theory supplies states and the effects.

Classical probability theory works like this. The system is a variable, a state is a probability distribution over its values, and an effect is the probability of an outcome given the value. Given a prior with full support, Bayes' rule turns each 
effect into a state and each pure state\footnote{or better each weighted component of an ensemble of that prior} into an effect, and, furthermore, the rule of total probability provides a common source. Whichever causal scenario produced the correlations, the other two scenarios could have produced them too. Telling them apart takes an intervention. This is why a classical probability table does not imply any causation.

However, we don't have to presuppose the world as classical. The mediating system can be of a more general kind, for example, it can be a quantum system, but it can more generally be a system of a theory that we do not know~\cite{Hardy,Barrett}. Can the probability table now imply causation? We know that quantum theory supplies the reverse experiment too, through the Petz map~\cite{Petz1986,Petz1988,LeiferPusey,ParzygnatBuscemi,SLB2026}. However not every theory does. For example, a system with a square state space, as in boxworld and related square-bit models~\cite{Barrett,ShortBarrett2010,Plavala2023,DallArnoEtAl2017,DallArnoTosiniBuscemi2024}, we exhibit a probability table that can be produced only in one direction since its reverse needs a measurement device that the square does not have. In this case we have that the reverse probability table exists, but the reverse experiment does not. In such a theory correlation can imply causation within the two direct-cause scenarios with a fixed mediating system. In fact, whoever knows that a square system carries the correlation can understand from just the probability table alone which one influenced the other.

We study in which theories this never happens, consistently with Bayesian retrodiction\footnote{Ideas from retrodiction have proved to be a powerful tool already in several areas of quantum physics, including fluctuation relations and quantum entropy production~\cite{BuscemiScarani2021,AwBuscemiScarani2021,BaiBuscemiScarani2026Entropy}, observational entropy and coarse-graining~\cite{BuscemiSchindlerSafranek2023,BaiEtAl2024Priors,NagasawaEtAl2025}, entropic uncertainty relations~\cite{KuangToriiBuscemi}, and a unified derivation of quantum $f$-divergences from retrodictive tests~\cite{Buscemi2026Divergences}.}. These are the theories that, in these scenarios, keep causation and inference separate~\cite{SchmidSelbySpekkens}, in the sense that the probability table tells us what to infer and, by itself, says nothing about the causal structure. 
While possible analogues of Bayesian inference have been studied within the fixed framework of quantum theory~\cite{LeiferSpekkens,ParzygnatBuscemi,SLB2026,BaiBuscemiScarani,Buscemi2026Learning}, in this work we take a different approach. 
Here we fix Bayesian inference and treat the physical theory itself as the unknown. We require that every measurement device has a reverse preparation, and every preparation a reverse measurement device, for the same type of system, such that the reversed experiment gives the same probability table with the same average state of the system. Most importantly, we take into account that a device is used in many experiments, and in all these experiments its reverse must depend only on the device and on the prior at its input, and reversing a sequence must agree with composing the reverses in the opposite order. In this sense Bayesian retrodiction becomes a physical experiment, as it is already, implicitly, in classical probability theory.

\begin{figure}[!t]
	\centering
	\resizebox{\columnwidth}{!}{\includegraphics[width=\columnwidth]{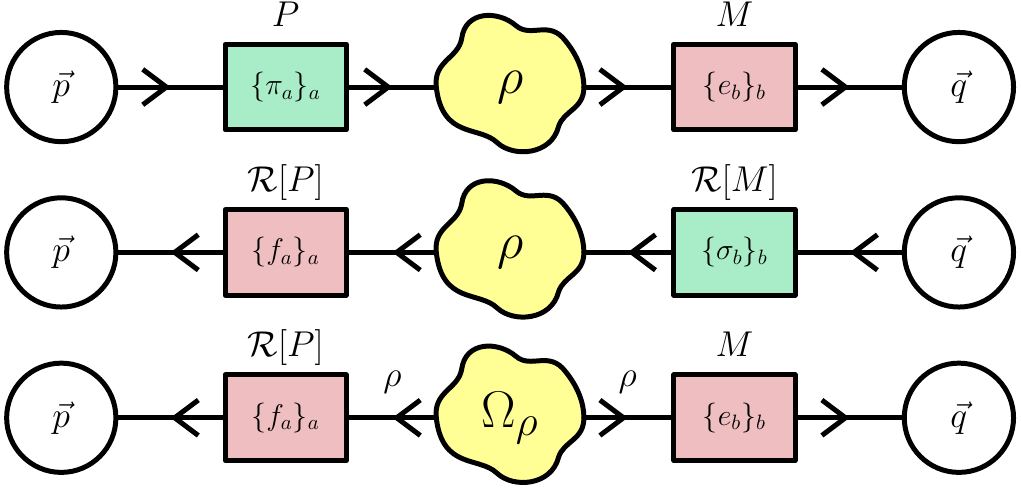}
	}
	\caption{The three causal interpretations of the same correlation $p(a,b)$. Circles are classical variables, green and red boxes are preparations and measurement devices. Top: $P$ prepares the states $\pi_a$, with average $\rho$, and $M$ measures the effects $e_b$. Middle: the reverse devices prepare $\sigma_b$ and measure $f_a$. Bottom: the common source $\Omega_\rho$ has local marginal $\rho$ on both sides and is measured with the same local measurement devices.
   $\mathcal{R}$ denotes the reverse induced by the chosen source.}
	\label{fig:pictures}
\end{figure}

Surprisingly we find out that this requirement is strong enough to almost uniquely recover the quantum state space. For the two direct cause scenarios, it forces Jordan state spaces, a family that contains classical systems and quantum systems over the real, complex and quaternionic numbers, and it makes every positive measurement available, that is it implies the no-restriction hypothesis~\cite{CDPPurification,JanottaLal,MuellerGPT}. 
To include the common-source picture, we additionally require each system to admit a pair of copies supporting a common source for every 
prior (Fig.~\ref{fig:pictures}), where the pair is itself a system of the theory. We call causally agnostic the theories with these common sources. Furthermore, if its states are also determined by local measurements (i.e. we have local tomography),
we remain with the state space of complex quantum theory.  
Essentially we find that what we will call \emph{consistency of physical Bayesian retrodiction} constrains the geometry of the state space and very few state spaces are compatible with it.

\paragraph{Consistent Physical Bayesian Retrodiction.} Essentially what we want to ask is for prepare-and-measure experiments to be Bayesian-reversible within the theory.  In order to formalise the requirements we use the language of GPTs~\cite{Hardy,Barrett,MuellerGPT}. A preparation device $P$, controlled by a label $a$ extracted from the distribution $\vec{p}$, produces the state $\pi_a$
. A measurement device $M$ with effects $e_b$ returns the outcome $b$ with probability $e_b(\pi_a)$, so that the probability table of the experiment is $p(a,b)=p_a\,e_b(\pi_a)$ and
  the state is the average $\rho=\sum_a p_a\pi_a$\footnote{Processes that create correlations between classical variables mediated by quantum systems have been evocatively called \enquote{quantum-inside}~\cite{BuscemiScarani2021,AwBuscemiScarani2021}; thus we might call these kinds of correlations \enquote{Causal GPT inside}, referring to the yellow blob systems of Figure~\ref{fig:pictures}.}.

We build the reverse experiment from the reverses of the two devices $P$ and $M$. In doing so we take into account that the same device is used in many experiments. All that each device receives from the rest of an experiment is the state at its input, which we call its prior. We require its reverse to depend only on the device and this prior, as in Bayes' rule. 
We also require reversal for all available transformations, and that reversing an experiment must give the same result whether a transformation is treated separately or combined with the preparation or measurement device.
We express this through a single assignment $\mathcal{R}$ on all available channels. For a channel $\Phi$ with prior $\rho$, we denote by $\mathcal{R}_\rho[\Phi]$ its reverse and by $\sigma=\Phi(\rho)$ the state at its output, which, in turn, will be the prior for any channel that follows $\Phi$. The preparation $P$ and the measurement device $M$ are two such channels, each with its own prior: the distribution $\vec{p}$ of the label for $P$, and the average state $\rho$ for $M$\footnote{When it is easy to infer from the context, we omit these two priors from the notation of their reverses, thus denoting the operation of reversing only by $\mathcal{R}$.}. The reverse $\mathcal{R}[M]$ is a preparation controlled by $b$ that produces the states $\sigma_b$, and $\mathcal{R}[P]$ is a measurement device with outcome $a$ and effects $f_a$. We require the following whenever the prior of a channel and the state at its output are interior states (that is the analogue of distributions with full support).

\emph{Physical reversal.} The reverse is an available channel from the output system of $\Phi$ to its input system, taking $\sigma$ back to $\rho$ when $\rho$ is the prior. Since the systems are fixed, the reversed experiment cannot replace the intermediate system by a classical memory. Such a memory, a classical mediating system of the correlations, would reproduce every probability table in every theory by carrying $b$ to the measurement device. For the measurement device $M$, recovering $\rho$ means $\sum_b e_b(\rho)\,\sigma_b=\rho$, so the states $\sigma_b$ average to its prior like classical posteriors. We impose only for the prior of $\Phi$ to be recovered.

\emph{Sequential consistency.} Reversing a sequence of channels agrees with reversing its components in the opposite order: $\mathcal{R}_\rho[\Psi\Phi]=\mathcal{R}_\rho[\Phi]\,\mathcal{R}_\sigma[\Psi]$.
This applies whenever both $\rho$, $\sigma=\Phi(\rho)$ and $\Psi(\sigma)$ are interior states. The experiment is the sequence $MP$, so its reverse is the reversed experiment $\mathcal{R}[P]\,\mathcal{R}[M]$. 

\emph{Classical Bayes.} For classical input and output, the reverse is given by Bayes' rule. This includes experiments whose intermediate system is nonclassical, such as $MP$. Its reverse must return $a$ with probability $p(a,b)/q_b$, where $q_b=e_b(\rho)$ is the probability of $b$. With sequential consistency, this gives $q_b\,f_a(\sigma_b)=p(a,b)$, so the reversed experiment reproduces the probability table.

We call the three requirements together \textit{consistent physical Bayesian retrodiction}.

We work in what we call a causal theory with a classical subtheory, that is essentially a finite dimensional GPT with a unique deterministic effect having classical probability theory as subtheory. In the End Matter we specify more in detail the assumptions. We note that we do not assume the no restriction hypothesis, 
but, as we will see, this will follow naturally from our assumptions.  

In this given setup we can finally state the first main theorem.

\begin{theorem}\label{thm:serial}
A finite-dimensional system can be included in a causal theory with a classical subtheory and with consistent physical Bayesian retrodiction on all available channels if and only if its state space is Jordan and it satisfies the no-restriction hypothesis.
\end{theorem}

The converse says that every Jordan state space can be equipped with a set of allowed channels that admits consistent physical Bayesian retrodiction.

\paragraph{Incompatible state space geometries.} In order to build an intuition for how this principle acts geometrically and to see how
strong it is, we consider the example of the square state space. With a square state space we mean the theory where every state is a point $(x,y)$ with $|x|,|y|\leq1$, as effects we consider the binary measurements of the two coordinates available. Now consider a preparation device $P$ that prepares the three corners $\pi_A=(1,1)$, $\pi_B=(1,-1)$ and $\pi_C=(-1,1)$ with probabilities $(1/4,1/2,1/4)$. The average state is $\rho=(1/2,0)$. The measurement device $M$ chooses the $x$ or the $y$ coordinate by flipping a fair coin, and records both the choice and the sign, with effects $e_{X,\pm}(x,y)=(1\pm x)/4$ and $e_{Y,\pm}(x,y)=(1\pm y)/4$.

Suppose that a reverse exists then we obtain a preparation $\mathcal R[M]$ of four states $\sigma_{X,\pm}$, $\sigma_{Y,\pm}$, and a measurement device $\mathcal R[P]$ with effects $f_A,f_B,f_C$. Using Bayes' rule we can compute that
$f_B(\sigma_{Y,-})=f_C(\sigma_{X,-})=1$ and $f_A(\sigma_{Y,+})=\tfrac12$.
For any point $s$ in the square one has $f((0,0))=[f(s)+f(-s)]/2\geq f(s)/2$. These values therefore require $f_B((0,0)),f_C((0,0))\geq1/2$ and $f_A((0,0))\geq1/4$, but this create a contradiction with the normalisation of the measurement $f_A((0,0))+f_B((0,0))+f_C((0,0))=1$. Therefore no reverse experiment is possible, even before requiring that it recovers the prior.

\paragraph{Rationale of the proof.} The central ideas of the proof are that the reverse of a device must work in every experiment with the same prior and that each reverse must recover their prior. Let us see what these imply. Classical Bayes and sequential consistency require
\begin{equation}\label{eq:basic}
q_b f_a(\sigma_b)=p_a e_b(\pi_a).
\end{equation}
Now, if we vary the preparation, the reverse of the measurement device stays fixed and, in the same way, if we vary the measurement device, the reverse of the preparation stays fixed. Hence these equalities constrain whole families of states and effects. More precisely, in the Supplemental Material (SM) we show that they determine an invertible linear correspondence $J_\rho$\footnote{We borrow the notation $J_\rho$ from the work of Petz~\cite{Petz2002}, where related state-dependent maps were used in the restricted framework of quantum theory (see also Refs.~\cite{PetzGhinea2011,BesenyeiPetz2011,Jencova2012,HiaiKosakiPetzRuskai2013,SuraceScandi2023,AbiusoEtAl2023,ScandiEtAl2025,SLB2026}).} between effects and (weighted) states, such that $q_b\sigma_b=J_\rho e_b$~\cite{SM}. Writing $u$ for the deterministic effect, its two normalisations are
\begin{equation}\label{eq:balance}
J_\rho u=\rho,\qquad u(J_\rho e)=e(\rho).
\end{equation}
This means that the same prior appears in two ways. On the one hand as the average of the reverse states and, on the other hand, as the state assigning the probabilities of the forward outcomes.

The scaffolding over which we built our proof can be identified in the works of Wilce and collaborators~\cite{Wilce2018,Wilce2019}, we essentially obtain their main ingredients from the condition of physical Bayesian consistency.

First of all we notice that 
both $J_\rho$ and its transpose $J_\rho^\top$ map the closed cone generated by the available effects bijectively onto the state cone, with positive inverses\footnote{Here the transpose is defined by duality, $f(J_\rho e)=e(J_\rho^\top f)$.}~\cite{SM}.

Then we use the state cone preserving maps $J_\rho J_\sigma^{-1}$ for taking generic $\sigma$ to generic $\rho$. Since these maps exist for every interior prior, then these maps, together with positive rescalings, connect all the interior points of the cone and this corresponds to having derived a property that is called homogeneity~\cite{BarnumGaeblerWilce}. Moreover, the same family of maps allows us to show that the available effects generate the full dual cone~\cite{SM}.

Keep following the Royal Road of Wilce~\cite{Wilce2018,Wilce2019} we are then left with one last property to obtain, namely strong self-duality. Strong self-duality means that an inner product identifies the state cone with its dual. Here, using again the maps $J_{\rho}$ and the property~\eqref{eq:balance} together with a theorem of Kai~\cite{Kai,SM}, we obtain strong self-duality. In this way we have obtained the two properties used in Wilce's route to Jordan models~\cite{Wilce2018,Wilce2019}, and then the Koecher--Vinberg theorem gives us the Jordan state space~\cite{Wilce2018}. 
The rest of the proof then follows and it can be found together with the detailed full proof in~\cite{SM}.

%

\paragraph{Common source scenario.} 
Up to this point we focussed on the first two lines of Fig.~\ref{fig:pictures} where the generic yellow system carried the correlation from a variable entering through a preparation to one coming out of a measurement device. Reversing only $P$ in the first line gives two measurement devices, and both variables become outcomes, as in the bottom of the figure. To realise this picture, we need to look for a source that sends one system to each device.
Its existence is an additional requirement, and, as we will see, the choice of a source will characterise the inversion of preparations and measurement devices.
To characterise this source first of all we need to be able to construct a joint system. To do so we consider the pair of systems $AA$ formed by two copies of the system $A$. For these pair of copies, we assume independent preparations and measurements~\cite{Hardy,Barrett}, that is, two local states $x,y$ give a product state $\iota(x,y)$, and two local effects $e,f$ give a product effect $j(e,f)$. These maps are positive and bilinear, so to behave well with classical probability, and the probabilities have the product form $j(e,f)(\iota(x,y))=e(x)f(y)$. The deterministic effect is $j(u,u)=u_{AA}$, and products of available local measurements are available on the pair. Furthermore, the pair is itself a system of the theory, so whatever we require of the systems we also require of the pair.

\paragraph{Causally agnostic theories.}  A generic pair source is a normalised state $\Omega$ of the pair, with local probabilities $\Omega(f,e)=j(f,e)(\Omega)$. We want to define the sources of the common source scenario. Let us start from the top picture of Fig.~\ref{fig:pictures}, where $P$ prepares $\pi_a$ with probability $p_a$ and $M$ measures it. To obtain the bottom picture, we want one source $\Omega_\rho$ that can reproduce every way of preparing $\rho$, that is, every ensemble generating $\rho$. The probabilities $p_a$ and states $\pi_a$ may change, but as long as $\sum_a p_a\pi_a=\rho$, the source must remain the same. An available measurement $(f_a)_a$ on the left must return $a$ with probability $p_a$ and leave the single system state $\pi_a$ on the right, where we keep $M$ unchanged. We require this possibility for every $P$, also with left and right exchanged\footnote{This is essentialy ensemble steering~\cite{HJW,LeiferSpekkens,BarnumGaeblerWilce}.}. We call such a source a \emph{common source} of $\rho$ when both its marginals equal $\rho$ and every available local effect leaves a physical (weighted) state on the other side.

To obtain the middle picture, we now keep the bottom experiment fixed and read it from the right. Outcome $b$ of $M$ occurs with probability $q_b=e_b(\rho)$ and leaves a state $\sigma_b$ on the left, where it is measured by the same $(f_a)_a$. Thus $M$ together with the source gives the reverse preparation $\mathcal{R}_\rho[M]$, while $(f_a)_a$ is the reverse measurement device $\mathcal{R}[P]$. The three pictures give
\begin{equation}
	p_a e_b(\pi_a)=\Omega_\rho(f_a,e_b)=q_b f_a(\sigma_b).
\end{equation}


For a classical prior $\vec p$, a common source is given by two perfectly correlated copies of a variable with distribution $\vec p$. For a complex quantum system, we choose the product maps $\iota(x,y)=x^T\otimes y$ and $j(f,e)=f^T\otimes e$, and we take the pure source $\Omega_\rho=|\psi_\rho\rangle\langle\psi_\rho|$, where $|\psi_\rho\rangle=(I\otimes\sqrt{\rho})\sum_i|i\,i\rangle$. Both local marginals are then equal to $\rho$ and $\Tr(f\sqrt{\rho}e\sqrt{\rho})=\Omega_\rho(f,e)=\Tr(e\sqrt{\rho}f\sqrt{\rho})$\footnote{We chose this particular quantum common source because it gives the Petz reverse devices. For the role of transposition in the Choi--Jamio{\l}kowski isomorphism, see Ref.~\cite{FrembsCavalcanti2024}.}.

We can finally give a name to the theories we are looking for. We call a system $A$ with a pair of copies $AA$ \emph{causally agnostic} when every interior prior $\rho$ has a common source $\Omega_\rho$. A theory is causally agnostic when every system has a pair, itself belonging to the theory, and all its systems are causally agnostic.

Once we choose one $\Omega_\rho$ for each interior $\rho$
we also fix the reverse preparations and measurement devices and even in this case each reverse depends only on the device and its prior, and the reversed experiment satisfies Eq.~\eqref{eq:basic}. In this way Bayes' rule becomes a physical experiment, and every prepare-and-measure experiment with an interior $\rho$ has the three pictures of Fig.~\ref{fig:pictures}, all connected through the chosen source\footnote{ Each device is replaced by its counterpart fixed by the source. When, instead, the observables and the update rules of the measurement are fixed, quantum correlations can reveal the causal structure~\cite{FitzsimonsJonesVedral,Ried2015} (see the End Matter).}. We remark that different choices of common sources can give different reverse preparations and measurement devices.

The common-source requirement can therefore be imposed independently of consistent physical Bayesian retrodiction. Nonetheless the following second main Theorem and Theorem~\ref{thm:serial}, starting from two different requirements, meet on Jordan state spaces, and are thus connected as we discuss in the End Matter.
We can now state the second main Theorem.

\begin{theorem}\label{lem:pictures}
	A causal theory with a classical subtheory is causally agnostic only if all its systems have a Jordan state space and satisfy the no-restriction hypothesis. Conversely, every Jordan system without exceptional sectors and satisfying the no-restriction hypothesis can be included in a causally agnostic theory of this kind.
\end{theorem}

\paragraph{Rationale of the proof.} In the forward direction we start by noticing that for each interior $\rho$, a common source defines two positive linear maps from effects to states on the opposite side. Since every preparation of $\rho$ can be obtained by measuring the other side, these maps send the cone generated by available effects onto the state cone. They are therefore invertible, while the equal marginals give the two normalisations of Eq.~\eqref{eq:balance}. We are thus dealing with maps analogous to the maps $J_{\rho}$ so we can apply the same state-space argument of Theorem~\ref{thm:serial}.
The authors of~\cite{BarnumGaeblerWilce,BUW2026} related ensemble steering to homogeneity and weak self-duality and proposed the equal-marginal requirement, here we extend that result using Kai’s theorem. Indeed we show that these requirements also give strong self-duality and we obtain the no-restriction hypothesis from the correspondence between measurements and ensembles.

The proof of the converse direction is constructive and its sketch can be found in the End Matter.

\paragraph{Local tomography.} Theorem~\ref{lem:pictures} leaves us with many Jordan state spaces. Let us finally see what happens if the pairs are also locally tomographic, namely if the states of a pair are uniquely characterised by the statistics of the product measurements. This is a strong assumption, in fact, it is already known that, once both the system and the pair have a Jordan structure, imposing local tomography we are essentially selecting state spaces of direct sums of complex quantum theory~\cite{BarnumWilce2014,vdW2019,BUW2026}. In our case we get the following proposition.

\begin{proposition}\label{thm:complex}
	In a causally agnostic theory, as in Theorem~\ref{lem:pictures}, the state space of a system with a locally tomographic pair is that of a finite-dimensional complex quantum system, possibly with superselection sectors.
\end{proposition}

In the SM we show that the Jordan sequential product factorises on product effects, so that the local-tomography theorem of Ref.~\cite{vdW2019} proves our theorem.

\paragraph{Conclusions.}

When we interact with the physical world we do it through classical information, both as input, the label that controls a preparation, and as output, the outcome that a measurement device returns. We cannot see directly what's in the middle. The way the world carries and transforms these data might not be classical at all, and for this reason imposing constraints on how the world should behave is a difficult task. In this work we have found, surprisingly, that a constraint on how the world behaves with respect to our processing of information is already a strong one, even though, it seems we assume little about the form of the states. For the first result we impose for physical Bayesian reverses that work consistently across experiments. For the second result we ask that the same prepare and measure single-system experiments can also be implemented through a common source. This is the sense in which we call a theory causally agnostic. Both these results constrains, out of all the possible geometries of state spaces, the single system to have a Jordan state space and unrestricted measurements. Adding local tomography leaves only state spaces of a finite-dimensional complex quantum system, possibly with superselection sectors.

The separation between Bayesian inference and causal explanation can therefore serve as a physical principle constraining the geometry of state spaces.

\noindent
\emph{Acknowledgments.}
The author acknowledges support from the French government under the France 2030 investment plan, as part of the Initiative d’Excellence d’Aix-Marseille Université-A*MIDEX, AMX-22-CEI-01.
We thank ChatGPT (OpenAI) for her assistance with searching the literature, developing parts of the proofs, checking derivations and preparing the LaTeX source and Claude (Anthropic) especially for the help in drafting the text and helping cleaning messy parts of the draft.

\bibliography{references_main}

\onecolumngrid
\clearpage
\twocolumngrid

\interfootnotelinepenalty=10000

\section*{End Matter}
\appendix
\setcounter{secnumdepth}{1}

\subsection*{Causal theories with a classical subtheory}\label{app:framework}

Theorems~\ref{thm:serial} and~\ref{lem:pictures} use the following assumptions, called G1--G2 in the SM~\cite{SM}.

\emph{G1. Finite-dimensional causal GPTs.} Each system has a finite-dimensional compact convex state space, and all its states can be prepared. Its unnormalised states form a cone $C$ spanning $V$, with a unique deterministic effect $u$ and normalisation condition $u(x)=1$. Available measurements are finite lists of positive effects summing to $u$; together they distinguish states. Available channels are positive linear maps preserving normalisation, closed under sequential composition and identified by their action on states.

\emph{G2. Classical probability as a subtheory.} The theory includes all finite classical systems and stochastic channels. Any finite collection of normalised states can be prepared under classical control, and measurement devices are the available channels with classical output. Preparations, measurement devices and channels can be randomised with arbitrary probabilities, keeping a record of the choice, and classical outcomes can be processed by stochastic maps.


\subsection*{Converse direction of Theorem~\ref{lem:pictures}}
We use the trick of representing a Jordan system without exceptional sectors by Hermitian matrices~\cite{BarnumGraydonWilce}. With the left copy represented by transposed matrices, a quantum purification gives the map $f\mapsto\sqrt{\rho}f\sqrt{\rho}$. The reverse devices obtained from this source are those of the Petz map in the quantum case. Both the outputs of this map and the effects $\rho^{-1/2}x_a\rho^{-1/2}$ belong to the algebra, since $aba$ belongs to it whenever $a$ and $b$ do. For every ensemble $\sum_a x_a=\rho$, these effects form a measurement with the same formula as the quantum pretty-good measurement~\cite{Belavkin1975,HausladenWootters1994,LeiferSpekkens}. Applied to one side of the common source, this measurement prepares that ensemble on the other. The SM constructs a theory containing the system and its pairs~\cite{SM}, and then the proof is finished.

\subsection*{Causal agnosticism and quantum states over time}

In the literature, when talking about causal neutrality, it is often recalled that the formalism of quantum theory is not causally neutral. Indeed, classical inference follows the same rules whatever the causal relation between the variables, while the conventional quantum formalism describes two systems at one time with a joint state and one system at two times with a single-system state and a channel. This idea is presented also by Leifer and Spekkens~\cite{LeiferSpekkens} in their seminal work on the topic. The search for a reason behind this asymmetry, or for a causally neutral reformulation of quantum theory, together with the idea of treating space and time on the same footing~\cite{FitzsimonsJonesVedral}, is at the origin of the line of research on quantum states over time~\cite{Horsman2017,FullwoodParzygnat,ParzygnatFullwood,LieNg}, which has also been extended beyond quantum theory~\cite{GoswamiBarvarBera}. Furthermore, in this rich literature it is clear that the correlations obtained with measurement devices on two quantum systems can sometimes reveal the causal structure~\cite{FitzsimonsJonesVedral,Ried2015,Song2024}. This, on the contrary, never happens for two classical variables when only their joint distribution is given and the causal mechanisms are unrestricted.

How can quantum theory then be causally agnostic? The point is that the two settings differ, and for this reason we prefer to speak of causal agnosticism.\footnote{The same adjective appears in Ref.~\cite{LieKwon}, where it refers to measurement devices whose implementation does not depend on how two regions are causally related.} In that literature, the variables are the quantum systems themselves, and one looks at the correlations between known measurement devices acting on them, each with an observable and a especially with an update rule. When two of these are used on one system at two times, the first one returns a classical record, but also prepares the state received by the second one. A possible understanding is therefore that, as in quantum causal models~\cite{CostaShrapnel,AllenEtAl2017}, a quantum measurement device acts as an intervention, and interventions can distinguish causal structures also in classical theory.

\subsection*{Common sources and consistent retrodiction}
The common-source requirement can be imposed independently of consistent physical Bayesian retrodiction. In fact the latter requires the reverse of more devices. It requires for \emph{every} channel to have an available reverse, and for this reversal to respect sequential composition. Common sources only return the reverse for preparations and measurement devices, while the reverse applied to a generic channel can be an unavailable channel of the theory. Nonetheless the two theorems, starting from two different requirements, meet on Jordan state spaces. In fact Theorem~\ref{lem:pictures} gives Jordan state spaces and unrestricted measurements and, by Theorem~\ref{thm:serial}, these state spaces admit a choice of channels and reverses supporting consistent physical Bayesian retrodiction. However, the reversal coming from consistent physical Bayesian retrodiction and the one from the common sources can be different, and sometimes it is not possible to choose a common source that returns a consistent physical Bayesian retrodiction. The SM gives two examples~\cite{SM}. In the first, the theory has common sources but no consistent reversal of all its channels. In the second, a consistent reversal exists, but no common source of the chosen pair gives that particular reversal.

This freedom in the choice of reversal is consistent with our weaker requirements, in  fact we do not impose involutivity, compatibility with parallel composition, or inversion of unitary channels, which enter the characterisation in Ref.~\cite{SLB2026}. In our construction we \textit{choose} the common sources that give the canonical Petz reversal in the quantum case.

\end{document}


\title{Supplemental Material to: Correlation without causation: quantum state spaces from Bayesian retrodiction}
	\author{Jacopo Surace}
	\affiliation{Aix-Marseille University, CNRS, LIS, Marseille, France}
	\maketitle

The basic idea behind all of the proofs is the following. A device can be used in many experiments composed by multiple devices, but for each device its reverse depends only on the device itself and on its prior. Therefore the same reverse must work in every experiment in which that device and that prior appear. For instance, the reverse of a preparation is one measurement device, and it has to reproduce Bayes' rule whatever measurement device is used in the forward experiment. This creates a map between states and effects and also a map between states and states and between effects and effects, and this is what connects Bayesian inference to the geometry of the state space.

Many steps of the proofs are known results, so before starting we recall what we owe and to whom. First of all, the route to the Jordan structure, through homogeneity and strong self-duality up to the Koecher--Vinberg theorem, is the one of the \enquote{Royal Road} of Wilce~\cite{Wilce2018,Wilce2019}, and actually many of the other ingredients come mostly from the work of Wilce and his collaborators. In order to use the results of Wilce and collaborators however it has resulted useful a theorem of Kai~\cite{Kai}. 
The fact that local tomography selects the complex case among the Jordan systems is due to Barnum and Wilce~\cite{BarnumWilce2014}, to van de Wetering~\cite{vdW2019} and to Barnum, Ududec and van de Wetering~\cite{BUW2026}. In quantum theory the relation between the reverse of a device and a bipartite state goes back to Leifer and Spekkens~\cite{LeiferSpekkens} and to Coecke and Spekkens~\cite{CoeckeSpekkens}. Finally, the requirements come from the axiomatic approach to retrodiction of Parzygnat and Buscemi~\cite{ParzygnatBuscemi}, developed further in a work by Li, Buscemi and myself~\cite{SLB2026}: those works fix quantum theory and look for the reverse, while here we fix the requirements and look for the theory.

\section{Assumptions and notation}\label{sec:assumptions}

We formalise our assumptions in the framework of finite dimensional Generalised Probabilistic Theories (GPTs)~\cite{Hardy,Barrett,MuellerGPT}.

\paragraph{G1. Finite-dimensional causal GPTs.}
Each system $A$ has a finite-dimensional compact convex state space, whose states can all be prepared. The unnormalised states form a cone $C_A$ spanning $V_A$, with a unique deterministic effect $u_A$~\cite{Chiribella2010}. Available measurements are finite lists of positive effects summing to $u_A$, and the available measurements distinguish states. Available channels are positive linear maps preserving normalisation, closed under sequential composition and identified by their action on states. 

\paragraph{G2. Classical probability as a subtheory.}
The theory includes all finite classical systems and stochastic channels. Any finite collection of normalised states can be prepared under classical control, and measurement devices are exactly the available channels with classical output. Preparations, measurement devices and channels can be randomised with arbitrary probabilities, keeping a record of the choice, and classical outcomes can be processed by stochastic maps.

We call a theory satisfying G1--G2 a \emph{causal theory with a classical subtheory}. Since it is often assumed, we remark that we are not assuming the no-restriction hypothesis.

\paragraph{Consistent physical Bayesian retrodiction.}
We assume a single retrodiction assignment for all available channels $\Phi$ and normalised interior priors $\rho$ whose output $\sigma=\Phi(\rho)$ is also interior, satisfying
\begin{align}\label{eq:retrodiction}
	\mathrm{R1}:&\quad \mathcal{R}_\rho[\Phi]\text{ is available and }\mathcal{R}_\rho[\Phi](\sigma)=\rho,\\
	\mathrm{R2}:&\quad \mathcal{R}_\rho[\Psi\Phi]=\mathcal{R}_\rho[\Phi]\mathcal{R}_\sigma[\Psi],\nonumber\\
	\mathrm{R3}:&\quad \bigl(\mathcal{R}_{\vec{p}}[P]\bigr)_{ab}=\frac{p_aP_{ba}}{q_b},\qquad \vec{q}=P\vec{p},\quad p_a,q_b>0.\nonumber
\end{align}
Here $P$ is a stochastic matrix. R1 requires the physical reverse to recover the prior. R2 reverses successive channels in the opposite order. R3 is Bayes' rule for classical channels, including those implemented through a nonclassical system. We remark, again, that the reverse is assigned to the channel and its prior, independently of the other devices used in the experiment.

R1 and R2 are among the retrodiction axioms of Refs.~\cite{ParzygnatBuscemi,SLB2026}, but here we do not assume involutivity and we do not impose any rule for parallel composition. In quantum theory, involutivity and parallel composition enter the characterisation of the Petz map~\cite{SLB2026}.

\Needspace{10\baselineskip}
\section{Theorem 1: Jordan state spaces}\label{sec:jordan}

Here a \emph{Jordan state space} is the set of trace-one positive elements of a finite-dimensional Euclidean Jordan algebra.

\begin{theorem}\label{thm:jordan}
Under G1--G2, consistent physical Bayesian retrodiction on all available channels forces every state space to be a Jordan state space, with all finite positive measurements available. Conversely, every finite-dimensional Jordan state space occurs in a theory with serial composition satisfying these conditions.
\end{theorem}


\begin{proof}
	We follow the \enquote{Royal Road} of Wilce's reconstruction~\cite{Wilce2018,Wilce2019}. First we prove that we have  homogeneity and strong self-duality, then we use the Koecher--Vinberg theorem. In our work homogeneity and strong self-duality come from requiring the same physical Bayesian reverse devices to work in every experiment. 
	
	\paragraph{Step 1.}
Fix a normalised interior prior $\rho=\sum_ap_a\pi_a$, with $p_a>0$, and let $P$ prepare this ensemble. By G2 and R1, its reverse is an available measurement $(f_a)_a$. Choose an available measurement device $M=(e_b)_b$ with all effects different from zero. Then $q_b=e_b(\rho)>0$. Let $\sigma_b$ be the normalised state prepared by $\mathcal{R}_\rho[M]$ on classical input $b$, and write $\tau_{M,b}=q_b\sigma_b$ for this state weighted by the probability of that outcome. The experiment $MP$ is a classical channel with matrix entries $e_b(\pi_a)$. By R2, reversing the whole experiment means reversing the two devices in the opposite order. Applying R3 then gives
	\begin{equation}\label{eq:Bayes-compatibility}
		f_a(\tau_{M,b})=p_a e_b(\pi_a).
	\end{equation}
	This is essentially Bayes' theorem, that is, it is the same probability table $p(a,b)$ read in the two directions. The reverse measurement $(f_a)_a$ was completely characterised by $P$ and $\vec{p}$ before $M$ was chosen, so Eq.~\eqref{eq:Bayes-compatibility} must hold for every measurement device $M$ with the same $f_a$. To see a case where this is impossible, we refer to the square example in the main text.
	
	Choose now an ensemble of $d=\dim V$ linearly independent normalised states $\pi_i$, with positive weights and average $\rho$. Set $F(v)_i=f_i(v)$ and $H(e)_i=p_ie(\pi_i)$. Since the $\pi_i$ form a basis, $H$ is invertible. Since measurements distinguish states (G1), the available effects span $V^*$.
	 Equation~\eqref{eq:Bayes-compatibility} reads $F(\tau_{M,b})=H(e_b)$, making $F$ onto and thus invertible. Therefore we obtain the invertible $J_{\rho}$
	\begin{equation}\label{eq:J}
		J_\rho \coloneqq F^{-1}H,\qquad \tau_{M,b}=J_\rho e_b.
	\end{equation}
	The weighted reverse state $J_\rho e_b$ depends only on the effect $e_b$ and the prior $\rho$. One can see that because of R1, these weighted states sum to $\rho$ and since $\sum_b e_b=u$, this gives $J_\rho u=\rho$. Each weighted state also has weight $q_b$, so $u(J_\rho e_b)=q_b=e_b(\rho)$. Because the available effects span $V^*$, this gives the second identity below:
	\begin{equation}\label{eq:balance}
		J_\rho u=\rho,\qquad J_\rho^\top u=\rho,
	\end{equation}
	where $J_\rho^\top$ is the transpose of the linear map $J_\rho$, defined by $f(J_\rho e)=e(J_\rho^\top f)$. The first condition says that the reverse states average to the prior. The second says that each reverse state has the same probability as its corresponding outcome in the forward experiment. For any ensemble of $\rho$, Eqs.~\eqref{eq:Bayes-compatibility} and~\eqref{eq:J} give $e_b(J_\rho^\top f_a)=e_b(p_a\pi_a)$ on a family that spans the space, therefore
	\begin{equation}\label{eq:ensemble-measurement}
		J_\rho^\top f_a=p_a\pi_a.
	\end{equation}
	Thus every ensemble of $\rho$ is obtained from an available measurement by applying $J_\rho^\top$ to its effects. We can see what we are talking about with an example. In quantum theory one can take $J_\rho(E)=\sqrt{\rho}\,E\sqrt{\rho}$. The reverse of a measurement device then prepares $\sqrt{\rho}\,E_b\sqrt{\rho}/q_b$, and the reverse of a preparation has effects $\rho^{-1/2}p_a\pi_a\rho^{-1/2}$. This is what is done when using the pretty good measurement~\cite{LeiferSpekkens}.
	
	We now want to show that both $J_\rho$ and $J_\rho^\top$ map $K$, the closed cone generated by the available effects, onto $C$, the cone of the states.

	Reversing measurement devices gives $J_\rho K\subseteq C$, and every positive state can, after rescaling, belong to an ensemble of $\rho$, so Eq.~\eqref{eq:ensemble-measurement} gives $C\subseteq J_\rho^\top K$.

	To show that equality holds, set $L=(J_\rho^\top)^{-1}J_\rho$. It sends $K$ into itself and it sends $u$  to $u$. Taking a basis of available effects $e_i$, since $u-e_i$ is the sum of the other measurement effects, both $u-e_i$ and $u+e_i$ belong to $K$. This means that their convex hull contains a neighbourhood of $u$, so $u$ is interior to $K$. This tells us that the compact convex set $\{e\in K:u-e\in K\}$ has nonzero volume. Since $L$ sends it into itself while preserving its volume\footnote{$L$ has determinant one since $J_\rho$ and $J_\rho^\top$ have the same determinant}, it must send it onto itself. The fact that $u$ is an interior point also allows every element of $K$ to be rescaled into this set, giving $LK=K$. Thus
	\begin{equation}\label{eq:balanced-cones}
		J_\rho K=J_\rho^\top K=C,\qquad J_\rho u=J_\rho^\top u=\rho.
	\end{equation}
	This proves that both $J_\rho$ and $J_\rho^\top$ map $K$ onto $C$, with positive inverses.
	
\paragraph{Step 2.}
To connect with Wilce's reconstruction, we first show that $C$ is homogeneous. This means that any interior state can be mapped to any other by an invertible linear map sending $C$ onto itself. We then show that $K=C^*$, so the maps obtained in Step~1 connect the state cone to its full dual cone.

To show homogeneity is easy once we have the map $J_{\rho}$. Let's call $B_\rho=J_\rho^\top$. By Eq.~\eqref{eq:balanced-cones}, both $B_\rho$ and $B_\rho^\top$ map $K$ onto $C$, with positive inverses, and send $u$ to $\rho$. Therefore $g_{\rho,\sigma}=B_\rho B_\sigma^{-1}$ maps $C$ onto itself and sends $\sigma$ to $\rho$: the first map sends $\sigma$ back to $u$, and the second sends $u$ to $\rho$. We can also connect unnormalised interior states. Indeed, if $x=t\rho$ and $y=s\sigma$, with $t,s>0$, then $(t/s)g_{\rho,\sigma}$ sends $y$ to $x$. Let $G$ be the group generated by the maps $g_{\rho,\sigma}$ and positive scalings. These maps connect all interior points of $C$, so $C$ is homogeneous~\cite{BarnumGaeblerWilce}.

We now want to show that $K=C^*$. We already know that $K\subseteq C^*$, because available effects are nonnegative on states. For the other inclusion, the idea is to start from $u\in K$ and reach every interior point of $C^*$ using maps that keep us inside $K$.

The maps we use are the inverse transposes $(g^{-1})^\top$, with $g\in G$. To see why they send $K$ onto itself, consider first $(g_{\rho,\sigma}^{-1})^\top=(B_\rho^\top)^{-1}B_\sigma^\top$, $B_\sigma^\top$ sends $K$ onto $C$, and $(B_\rho^\top)^{-1}$ sends $C$ back onto $K$. Composing these maps and including positive scalings preserves this property, so it holds for every $g\in G$.

To show that these maps can reach the whole interior of $C^*$, we use the Vinberg map  $d_C(x)=-\nabla_x\log\varphi_C(x)$, where $\varphi_C(x)=\int_{C^*}e^{-\xi(x)}\,d\xi$~\cite{Kai}. Here $x$ is an interior point of $C$, and the integral runs over all positive linear functionals $\xi$ in the dual cone $C^*$. For a homogeneous cone, $d_C$ maps $\intr C$ bijectively onto $\intr C^*$~\cite{Kai}\footnote{Computing the gradient gives $d_C(x)=\varphi_C(x)^{-1}\int_{C^*}\xi\,e^{-\xi(x)}\,d\xi$. the Vinberg map sends $x$ to an average of positive functionals in $C^*$ with weight $e^{-\xi(x)}$, so $d_C(x)$ is a positive functional.}.

We now show that the Vinberg map relates the transformation $x\mapsto gx$ of states to the transformation $\xi\mapsto(g^{-1})^\top\xi$ of positive functionals. For $g\in G$, the transpose is defined by $(g^\top\xi)(x)=\xi(gx)$ and sends $C^*$ onto itself. In the integral for $\varphi_C(gx)$, we can therefore change variables to $\eta=g^\top\xi$. Since $d\xi=|\det g|^{-1}d\eta$, this gives
\begin{align*}
\varphi_C(gx)&=\int_{C^*}e^{-\xi(gx)}\,d\xi\\
&=|\det g|^{-1}\int_{C^*}e^{-\eta(x)}\,d\eta
=|\det g|^{-1}\varphi_C(x).
\end{align*}
Taking the logarithm and differentiating with respect to $x$, the determinant term is constant, while the chain rule gives $g^\top d_C(gx)=d_C(x)$. Thus
\begin{equation}\label{eq:characteristic}
d_C(gx)=(g^{-1})^\top d_C(x).
\end{equation}
This says that whenever $g$ sends $x$ to $x'$, its inverse transpose sends $d_C(x)$ to $d_C(x')$.

In Step~1 we showed that $u\in\intr K$, so $u$ is also interior to $C^*$. Since $d_C$ is a bijection, we can choose $x_0\in\intr C$ with $d_C(x_0)=u$. Now take any $\zeta\in\intr C^*$ and choose $x_\zeta\in\intr C$ with $d_C(x_\zeta)=\zeta$. Homogeneity gives a map $g\in G$ sending $x_0$ to $x_\zeta$, and Eq.~\eqref{eq:characteristic} then gives $\zeta=(g^{-1})^\top u$. Since this inverse transpose sends $K$ onto itself, $\zeta$ belongs to $K$. We have therefore reached every interior point of $C^*$ while staying inside $K$. Finally, $K$ is closed, so it also contains the boundary of $C^*$. Together with $K\subseteq C^*$, this proves $K=C^*$.

\paragraph{Step 3.}
The next property needed in Wilce's reconstruction is strong self-duality, that is there is a positive-definite inner product under which $C$ is its own dual cone. To prove this, we use an analogue of a familiar property of positive-definite matrices $X\leq Y$ if and only if $Y^{-1}\leq X^{-1}$  \footnote{We have  $x\leq_C y$ when $y-x\in C$, and use the same convention for the order on $C^*$}. Since $C$ is homogeneous, Kai's Theorem A~\cite{Kai} says that it is enough to prove the corresponding order-reversing property for the Vinberg map
\begin{equation}\label{eq:order-reversal}
x\leq_C y\quad\Longleftrightarrow\quad d_C(y)\leq_{C^*}d_C(x),\qquad x,y\in\intr C.
\end{equation}
We first compare every $x$ with one reference point, then use homogeneity to replace that reference point by any $y$.

The inverse transposes in Step~2 connect all interior points of $C^*$, so the dual cone is homogeneous as well. We choose $x_\star=d_{C^*}(u)\in\intr C$ as a reference point for the comparisons below. 

For any $x\in\intr C$, set $t=u(x)>0$, $\rho=x/t$, and $B_x=tB_\rho$. By Eq.~\eqref{eq:balanced-cones} and $K=C^*$, both $B_x$ and $B_x^\top$ map $C^*$ onto $C$, with positive inverses, and satisfy $B_xu=B_x^\top u=x$.

Now we keep $x$ and its map $B_x$ fixed, and take $v\in\intr C^*$. In the integral defining $\varphi_C(B_xv)$, change variables to $\eta=B_x^\top\xi$. This time the substitution sends $C^*$ onto $C$, and $\xi(B_xv)=v(\eta)$, so
\begin{align*}
\varphi_C(B_xv)&=|\det B_x|^{-1}\int_C e^{-v(\eta)}\,d\eta\\
&=|\det B_x|^{-1}\varphi_{C^*}(v).
\end{align*}
Taking the logarithm and differentiating with respect to $v$, while keeping $B_x$ fixed, gives $B_x^\top d_C(B_xv)=d_{C^*}(v)$. At $v=u$, we can use $B_xu=x$ to obtain $B_x^\top d_C(x)=d_{C^*}(u)=x_\star$.

We now have the comparison we were looking for. The same map $B_x^\top$ sends $u$ to $x$ and $d_C(x)$ to $x_\star$, so it sends their difference $d_C(x)-u$ to $x_\star-x$. Since this map and its inverse preserve positivity, the first difference belongs to $C^*$ if and only if the second belongs to $C$. In other words,
\begin{equation*}
x\leq_C x_\star \quad\Longleftrightarrow\quad  u\leq_{C^*}d_C(x).
\end{equation*}
Furthermore we also have that if  $x=x_\star$, the map $B_{x_\star}^\top$ sends both $u$ and $d_C(x_\star)$ to $x_\star$. Its invertibility gives $d_C(x_\star)=u$, so the comparison above is Eq.~\eqref{eq:order-reversal} with $y=x_\star$.

Finally, take any $y\in\intr C$. Homogeneity gives a map $g\in G$ with $gx_\star=y$. Since $g$ and its inverse preserve the order on $C$, we can move the comparison back to the reference point
\begin{align*}
x\leq_C y&\quad\Longleftrightarrow\quad g^{-1}x\leq_C x_\star\\
&\quad\Longleftrightarrow\quad u\leq_{C^*}d_C(g^{-1}x).
\end{align*}
We now apply $(g^{-1})^\top$ to both sides of the inequality $u\leq_{C^*}d_C(g^{-1}x)$. Since this map and its inverse preserve positivity, the inequality is equivalent to
\begin{equation*}
(g^{-1})^\top u\leq_{C^*}(g^{-1})^\top d_C(g^{-1}x).
\end{equation*}
On the right, Eq.~\eqref{eq:characteristic}, applied to $g^{-1}$, gives $d_C(g^{-1}x)=g^\top d_C(x)$. The two transpose maps then cancel, and we get
\begin{equation*}
(g^{-1})^\top d_C(g^{-1}x)=(g^{-1})^\top g^\top d_C(x)=d_C(x).
\end{equation*}
On the left, we use $u=d_C(x_\star)$ and apply Eq.~\eqref{eq:characteristic} to $g$. Since we chose $g$ so that $gx_\star=y$, this gives
\begin{equation*}
(g^{-1})^\top u=(g^{-1})^\top d_C(x_\star)=d_C(gx_\star)=d_C(y).
\end{equation*}
The transformed inequality is therefore $d_C(y)\leq_{C^*}d_C(x)$. Combining this with the previous equivalences, we obtain $x\leq_C y$ if and only if $d_C(y)\leq_{C^*}d_C(x)$, proving Eq.~\eqref{eq:order-reversal} for every interior $x,y$.

Kai's theorem therefore implies that $C$ is symmetric. In particular, there is a positive-definite inner product under which $C$ is self-dual. This is the strong self-duality needed for the next step.
	
	\paragraph{Step 4.}
	We now have homogeneity and strong self-duality, so we can apply the Koecher--Vinberg theorem~\cite{Wilce2018}, as in Wilce's reconstruction~\cite{Wilce2018,Wilce2019}. It says that, up to a linear change of coordinates, $C$ is the set $E_+$ of positive elements (the squares $a\circ a$) of a Jordan algebra $E$. In quantum theory, $E_+$ is the set of positive semidefinite matrices. The coordinates can be chosen so that $u$ is the trace
	, so the normalised states are the elements of $E_+$ with trace one, the analogue of density matrices.

	It remains to prove the no-restriction hypothesis, that is, every finite list of positive functionals summing to $u$ is an available measurement. Choose such a list $(e_i)_i$ and a normalised interior state $\rho$. The states $B_\rho e_i$ form an ensemble of $\rho$, because they are positive and $\sum_iB_\rho e_i=B_\rho u=\rho$. By Eq.~\eqref{eq:ensemble-measurement}, there is an available measurement $(f_i)_i$ with $B_\rho f_i=B_\rho e_i$. Since $B_\rho$ is injective, $f_i=e_i$, so the effects form an available measurement. This completes the forward direction.

%
%
	
	\paragraph{Step 5.}
	The forward direction used only the reversals of preparations and measurement devices. For the converse, we have to construct a theory with a consistent reversal assignment on all available channels. We take Jordan state spaces with all positive trace-one states, all positive measurements and all positive trace-preserving maps as channels, with classical systems encoded using direct sums. This gives G1 and G2.

For retrodiction, we use the Jordan version of the Petz construction~\cite{Petz1986,Petz1988,ParzygnatBuscemi,SLB2026}. Choose $J_\rho=Q_{\sqrt{\rho}}$, where\footnote{For matrices it becomes $Q_ab=aba$.} $Q_ab=2a\circ(a\circ b)-a^2\circ b$, the Jordan analogue of the map $e\mapsto\sqrt{\rho}\,e\sqrt{\rho}$. For interior $\rho$, this map has the three properties we need: it and its inverse are positive, it is self-adjoint for the trace inner product, and it sends $1$ to $\rho$. Whenever $\rho$ and $\sigma=\Phi(\rho)$ are normalised interior states, define\footnote{We write $\Phi^*$ for the dual map, defined by
	$(\Phi^*e)(x)=e(\Phi(x))$. Using the trace, this is the adjoint satisfying $\tr((\Phi^*e)\circ x)=\tr(e\circ\Phi(x))$.}
\begin{equation}\label{eq:channel-reverse}
\mathcal{R}_\rho[\Phi]=J_\rho\Phi^*J_\sigma^{-1}.
\end{equation}
	
	The reverse is positive because its three factors are positive. It restores the prior because $J_\sigma^{-1}$ sends $\sigma$ to $1$, $\Phi^*$ leaves $1$ unchanged, and $J_\rho$ sends $1$ to $\rho$. Its adjoint sends $1$ to $\rho$, then to $\sigma$, and finally back to $1$. Thus the adjoint preserves the unit, which means that the reverse preserves the trace. The reverse is therefore an available channel satisfying R1.
	
	For successive channels, the middle factors $J_\sigma^{-1}J_\sigma$ cancel when their reverses are composed, giving R2. On classical systems, $J_{\vec p}=\diag(\vec p)$, so the formula becomes Bayes' rule, giving R3. This completes the converse.
\end{proof}

\section{Theorem 2: causally agnostic theories}\label{sec:three}

Let us now return to the prepare-and-measure experiments of a single system, this time without assuming R1--R3. We study whether one source at each interior $\rho$ can reproduce every preparation of $\rho$, while keeping the measurement device unchanged. For this we first need a pair of systems, and then a source with the properties described below.

\paragraph{Pairs of systems.}
A \emph{pair} of a system $A$ is a system $AA$ formed by two copies of $A$ that can be prepared and measured independently. We therefore ask for product preparations $\iota:V\times V\to V_{AA}$ and product effects $j:V^*\times V^*\to V_{AA}^*$, both positive and bilinear, with
\begin{equation}\label{eq:independent-products}
	j(f,e)\bigl(\iota(x,y)\bigr)=f(x)\,e(y),\qquad j(u,u)=u_{AA}.
\end{equation}
Essentially, the probabilities of independent devices must have product form~\cite{BarnumGraydonWilce}. Products of available local measurements are available on the pair. The maps $\iota$ and $j$ tell us how the local states and effects are represented on the pair.


\paragraph{Common sources.}
For a normalised state $\Omega$ of the pair, write $\Omega(f,e)=j(f,e)(\Omega)$ for the joint probability of effects $f$ on the left and $e$ on the right. For a source $\Omega_\rho$, define $T_\rho:V^*\to V$ by $e(T_\rho f)=\Omega_\rho(f,e)$. Its transpose describes the opposite direction as $f(T_\rho^\top e)=\Omega_\rho(f,e)$. We call $\Omega_\rho$ a \emph{common source} of $\rho$ when
\begin{enumerate}[label=(\alph*)]
	\item Both local marginals equal $\rho$, that is $T_\rho u=T_\rho^\top u=\rho$.
	\item Every available local effect leaves a physical weighted state on the other side, that is $T_\rho f\in C$ and $T_\rho^\top e\in C$ for available effects $f$ on the left and $e$ on the right.
	\item Every preparation ensemble $\rho=\sum_a p_a\pi_a$ can be obtained by an available measurement $(f_a)_a$ on the left, with $T_\rho f_a=p_a\pi_a$, or equivalently $\Omega_\rho(f_a,e)=p_a e(\pi_a)$ for every available effect $e$ on the right. The same requirement holds with left and right exchanged.
\end{enumerate}
For each prior $\rho$, we choose one source $\Omega_\rho$. Keeping this source fixed, we must be able to prepare every ensemble with average $\rho$ on either side by measuring the other. Different ensembles may require different measurements, and preparing the same ensemble on opposite sides may also require different measurements~\cite{HJW,BarnumGaeblerWilce}.


\begin{definition}\label{def:agnostic}
	A system $A$ with a pair is \emph{causally agnostic} when every normalised interior state has a common source. A theory is causally agnostic when every system has a pair, which is again a system of the theory, and all its systems are causally agnostic.
\end{definition}

%

\begin{theorem}\label{thm:three}
	Consider the following two properties of a system $A$.
	\begin{enumerate}[label=(\roman*)]
		\item $A$ can be included in a causally agnostic theory satisfying G1--G2.
		\item $A$ has a Jordan state space, namely its normalised states are the trace-one positive elements of a Euclidean Jordan algebra, and it satisfies the no-restriction hypothesis.
	\end{enumerate}
	Then (i) implies (ii). Conversely, (ii) implies (i) whenever the Jordan algebra has no exceptional sector.
\end{theorem}

\begin{proof}
	For the forward direction, suppose that every normalised interior state $\rho$ has a common source, with map $T_\rho$, and let $K$ be the closed cone generated by the available effects. Properties (b) and (c) give $T_\rho K=T_\rho^\top K=C$. Indeed, every positive state belongs, after rescaling, to an ensemble of $\rho$. Thus both maps are invertible. Property (a) gives $T_\rho u=T_\rho^\top u=\rho$, so $J_\rho=T_\rho^\top$ satisfies the conditions of Eq.~\eqref{eq:balanced-cones}, while property (c) gives Eq.~\eqref{eq:ensemble-measurement}.Thus $T_\rho^\top$ is an analogous of $J_\rho$ in Theorem~\ref{thm:jordan} and satisfies the same conditions, so we can apply the same state-space argument. Steps~2--4 of that proof give the Jordan state space and all positive measurements.

For the converse, take a Jordan system $A$ without exceptional sectors. Its algebra can be represented as a unital Jordan subalgebra of $\Herm(\mathcal{H})$ for a finite-dimensional complex Hilbert space $\mathcal{H}$~\cite{JordanVonNeumannWigner,BarnumGraydonWilce}. This representation exists for real, complex and quaternionic matrix algebras, for spin factors, and for their direct sums. We call the represented algebra $A$ as well.

We can therefore describe the local system using complex quantum states. More precisely, the states are the density matrices belonging to $A$, the effects are the matrices $e\in A$ with $0\leq e\leq I$, and the probabilities are $\Tr(ex)$.  Each original state or effect has one matrix representative, and each of these matrices corresponds to a state or effect of the original system, with the same probabilities. Since they are interchangeable, we are going to use the same symbols for both.

We will use two properties of this representation. First, if $a,b\in A$, then $aba\in A$. Second, an interior state $\rho$ is positive definite, and $\sqrt{\rho}$ and $\rho^{-1/2}$ belong to $A$, since they are polynomials in $\rho$. 

We first take as pair the full quantum state space on $\mathcal{H}\otimes\mathcal{H}$. In a fixed basis, we define
\begin{equation}\label{eq:canonical-products}
\iota(x,y)=x^T\otimes y,\qquad j(f,e)=f^T\otimes e.
\end{equation}
With the trace we get Eq.~\eqref{eq:independent-products}.

For an interior prior $\rho$, take the quantum state $\Omega_\rho=|\psi_\rho\rangle\langle\psi_\rho|$, where
\begin{equation}\label{eq:schmidt-source}
|\psi_\rho\rangle=(I\otimes\sqrt{\rho})\sum_i|i\,i\rangle.
\end{equation}
We compute the probabilities of effects as follows
\begin{equation*}
\Omega_\rho(f,e)=\langle\psi_\rho|f^T\otimes e|\psi_\rho\rangle=\Tr(e\sqrt{\rho}f\sqrt{\rho}).
\end{equation*}
Thus the weighted state left on the right after outcome $f$ is $T_\rho f=\sqrt{\rho}f\sqrt{\rho}$. By the properties above, this matrix belongs to $A$, so it represents a weighted state of the original Jordan system.

The map satisfies $T_\rho^\top=T_\rho$ and $T_\rho I=\rho$, so both local marginals are $\rho$, giving (a). It preserves positivity, giving (b). Now for any ensemble $\sum_i x_i=\rho$, consider $f_i=\rho^{-1/2}x_i\rho^{-1/2}$. These matrices belong to $A$, are positive and sum to $I$, so they form an available measurement. Since $T_\rho f_i=x_i$ and $T_\rho^\top=T_\rho$, the ensemble is prepared from either side, giving (c)~\cite{HJW}.

The reverse devices are those of the Petz construction used in the proof of Theorem~\ref{thm:jordan}, since
\begin{align}\label{eq:canonical-source-devices}
J_\rho&=T_\rho^\top=Q_{\sqrt{\rho}},\\
f_a&=\rho^{-1/2}x_a\rho^{-1/2},\qquad q_b\sigma_b=\sqrt{\rho}e_b\sqrt{\rho},\nonumber
\end{align}
where $x_a=p_a\pi_a$ and $q_b=e_b(\rho)$. The three pictures therefore give
\begin{equation}\label{eq:canonical-three-pictures}
q_b\Tr(f_a\sigma_b)=j(f_a,e_b)(\Omega_\rho)=\Tr(e_bx_a).
\end{equation}
The local effect $f_a$ is represented on the source's left factor by $f_a^T\otimes I$. The matrix marginal on the left factor is $\rho^T$, and its local marginal with respect to the embedding in Eq.~\eqref{eq:canonical-products} is $\rho$. This specifies how the same local measurement devices are used in the reverse and common-source experiments.

The fact that here we constructed the pair using complex quantum states is not reducing the generality of the proof, in fact we can obtain smaller pairs by imposing additional linear constraints on the quantum states and effects. Choose a unital Jordan subalgebra $Z\subseteq\Herm(\mathcal{H}\otimes\mathcal{H})$ containing all $a^T\otimes b$ with $a,b\in A$, and require the matrices representing the pair's states and effects to belong to $Z$. This keeps all product preparations and measurements available while restricting the pair to fewer independent parameters.

The (quantum) source $\Omega_\rho$ may lie outside $Z$, so we need to replace it with a state in $Z$ giving the same local probabilities. It is enough to take $\Omega_\rho^Z=P_Z(\Omega_\rho)$, where $P_Z$ is the orthogonal projection onto $Z$ for the matrix trace inner product. By definition of this projection,
\begin{equation*}
\Tr(\Omega_\rho^Z z)=\Tr(\Omega_\rho z),
\qquad z\in Z.
\end{equation*}
Since $\Omega_\rho$ is a (quantum) state, $\Tr(\Omega_\rho^Z z)\geq0$ for every positive $z\in Z$. Self-duality means that this condition guarantees $\Omega_\rho^Z\geq0$. Also, $I\otimes I\in Z$, so choosing $z=I\otimes I$ gives $\Tr\Omega_\rho^Z=\Tr\Omega_\rho=1$. Thus $\Omega_\rho^Z$ is a state.

Since every product effect $j(f,e)$ belongs to $Z$, the same equality tells us that all local probabilities are preserved. These probabilities determine the weighted state left on either side after an outcome on the other. Thus the same measurements still prepare the same ensembles, and properties (a)--(c) continue to hold.

We can take for example a classical systems, requiring the matrices to be diagonal gives the classical pair and the source $\sum_i p_i|i\,i\rangle\langle i\,i|$, or we can take real quantum systems, requiring real entries gives a real pair.

Finally, take all Jordan systems without exceptional sectors, with all states, positive measurements and positive trace-preserving maps. This theory satisfies G1--G2 as in Step~5 of Theorem~\ref{thm:jordan}. Every pair constructed above belongs to the same class and can itself be paired. Choosing classical pairs for classical systems therefore gives a causally agnostic theory containing $A$.

\end{proof}

\section{Proposition 1: Local Tomography}

\begin{proposition}\label{thm:complex}
Let $A$ and $Z$ be Jordan systems with all positive measurements, where $Z$ is a pair of $A$. If the pair is locally tomographic, then $A\cong\bigoplus_k\Herm_{n_k}(\mathbb{C})$ for some positive integers $n_k$.

Conversely, every $A$ of this form, with all positive measurements, admits such a pair.
\end{proposition}

\begin{proof}
Local tomography is known to select the complex case among Jordan systems, under different assumptions on the composites~\cite{BarnumWilce2014,vdW2019,Niestegge2020,BUW2026}. Here we apply Theorem~3 of Ref.~\cite{vdW2019}. Its conditions, appearing in its Definition~4, are two:  $Z$ is $A\otimes A$ as a vector space, and the sequential product of two product effects is the product of the local sequential products. We check them in turn.

Since $j$ is bilinear, it defines a linear map from $A\otimes A$ to $Z$. This map is injective. If $t=\sum_k e_k\otimes f_k$ is mapped to zero, evaluating on the product states $\iota(x,y)$ gives $\sum_k e_k(x)f_k(y)=0$ for all local states $x,y$, by Eq.~\eqref{eq:independent-products}. The local states span $A$, so $t=0$. The map is also onto, because local tomography says that the product effects span $Z$. We can therefore identify $Z$ with $A\otimes A$ as a vector space.

For the second part, in order to follow the notation of van de Wetering~\cite{vdW2019}, we call $a\mathbin{\&}c=Q_{\sqrt a}c$. Furthermore, for $x\in A$ we write $x_L=j(x,u)$ and $x_R=j(u,x)$ for its representation on the first and on the second copy, respectively. What we want to do is to compare $j(a,b)\mathbin{\&}j(c,d)$ with $j(a\mathbin{\&}c,b\mathbin{\&}d)$.

Let us start by computing the sequential product of two product effects. First of all, we choose spectral decompositions\footnote{For a Jordan algebra any element $x$ can be written as $x=\sum_i x_i p_i$, where the $x_i$ are real eigenvalues and the $p_i$ are projections representing pure states. They satisfy $p_i\circ p_j=\delta_{ij}p_i$ and $\sum_i p_i=u$. For complex Hermitian matrices, these are the usual rank-one projections.} $a=\sum_i a_i p_i$ and $b=\sum_j b_j q_j$, where the $p_i$ are mutually orthogonal pure states summing to $u$, and the same holds for the $q_j$. Notice that these elements also represent effects, each of which gives probability one on its corresponding state. Thus Eq.~\eqref{eq:independent-products} gives $j(p_i,q_j)\bigl(\iota(p_i,q_j)\bigr)=1$.

Let us see what this tells us about $E_{ij}=j(p_i,q_j)$. We know that this effect is pure (see Lemma 71 of~\cite{BUW2026}), so in a Jordan system it has the form $E_{ij}=\lambda\,r$, where $r$ is a projection representing a pure state and $0<\lambda\leq1$. Multiplying $r$ by $\lambda$ multiplies all its outcome probabilities by $\lambda$. Since the probabilities assigned by $r$ are at most one, those assigned by $E_{ij}$ are at most $\lambda$. We have just found a state on which $E_{ij}$ gives probability one, so necessarily $\lambda=1$. Therefore $E_{ij}=r$ is a projection.

Finally, these projections sum to $j(u,u)=u_Z$.

Thanks to bilinearity, we have that $a_L=\sum_{i,j}a_iE_{ij}$ and $b_R=\sum_{i,j}b_jE_{ij}$, which means that both elements are combinations of the same orthogonal projections. Then, their sequential product is computed entry by entry and we get $a_L\mathbin{\&}b_R=b_R\mathbin{\&}a_L=\sum_{i,j}a_i b_jE_{ij}=j(a,b)$. Since $a$ and $b$ are arbitrary effects, this identity holds for every effect of the first copy together with every effect of the second one.

We have just shown that the sequential product of two effects from different copies is the same in both orders. This allows us to apply axiom~S5 in Definition~2 of Ref.~\cite{vdW2019}. Let us write $v$ and $w$ for two such effects. We can then regroup their nested product, exchange their order, and regroup it back
\begin{align*}
v\mathbin{\&}(w\mathbin{\&}z)
&=(v\mathbin{\&}w)\mathbin{\&}z\\
&=(w\mathbin{\&}v)\mathbin{\&}z\\
&=w\mathbin{\&}(v\mathbin{\&}z).
\end{align*}
The first and last equalities use S5, while the middle one uses $v\mathbin{\&}w=w\mathbin{\&}v$. So we can exchange the order of effects from different copies in the nested products below. Hence, the sequential product of two product effects has the form
\begin{align*}
j(a,b)\mathbin{\&}j(c,d)
&=(a_L\mathbin{\&}b_R)\mathbin{\&}(c_L\mathbin{\&}d_R)\\
&=a_L\mathbin{\&}\bigl(b_R\mathbin{\&}(c_L\mathbin{\&}d_R)\bigr)\\
&=a_L\mathbin{\&}\bigl(c_L\mathbin{\&}(b_R\mathbin{\&}d_R)\bigr).
\end{align*}

Let us now move to the product of the local sequential products. If $x=\sum_i x_i p_i$, then $x_L=\sum_i x_i(p_i)_L$, where the $(p_i)_L$ are orthogonal projections by the argument above. We then have $x^2=\sum_i x_i^2 p_i$, so $(x^2)_L=\sum_i x_i^2(p_i)_L=x_L^2$. For positive $x$, the same argument gives $(\sqrt{x})_L=\sum_i\sqrt{x_i}(p_i)_L=\sqrt{x_L}$.

We can now do the same for the Jordan product. We have $2x\circ y=(x+y)^2-x^2-y^2$, so, using linearity and what we just showed for squares, this gives $2(x\circ y)_L=(x_L+y_L)^2-x_L^2-y_L^2$, which is also $2x_L\circ y_L$. Hence $(x\circ y)_L=x_L\circ y_L$. We can now do the same for the sequential product. We have $a\mathbin{\&}c=2\sqrt a\circ(\sqrt a\circ c)-a\circ c$, so, using what we just showed for Jordan products and square roots, this gives
\begin{equation*}
(a\mathbin{\&}c)_L=2\sqrt{a_L}\circ(\sqrt{a_L}\circ c_L)-a_L\circ c_L=a_L\mathbin{\&}c_L.
\end{equation*}
The same reasoning applies to the second copy, giving $(b\mathbin{\&}d)_R=b_R\mathbin{\&}d_R$.

Finally, let's write $h=(b\mathbin{\&}d)_R=b_R\mathbin{\&}d_R$. From the first calculation, we know that $j(x,y)=y_R\mathbin{\&}x_L$. We apply this to the two effects $a\mathbin{\&}c$ and $b\mathbin{\&}d$. Since $h$ belongs to the second copy, we can then exchange its order with $a_L$ and $c_L$, using the rule we proved above. So the product of the local sequential products has the form
\begin{align*}
j(a\mathbin{\&}c,b\mathbin{\&}d)
&=(b\mathbin{\&}d)_R\mathbin{\&}(a\mathbin{\&}c)_L\\
&=h\mathbin{\&}(a_L\mathbin{\&}c_L)\\
&=a_L\mathbin{\&}(h\mathbin{\&}c_L)\\
&=a_L\mathbin{\&}(c_L\mathbin{\&}h)\\
&=a_L\mathbin{\&}\bigl(c_L\mathbin{\&}(b_R\mathbin{\&}d_R)\bigr).
\end{align*}As we can see, the two expressions coincide, and so we finally get $j(a,b)\mathbin{\&}j(c,d)=j(a\mathbin{\&}c,b\mathbin{\&}d)$.

Both parts of the condition hold, so Theorem~3 of Ref.~\cite{vdW2019} identifies $A$ with the self-adjoint part of a finite-dimensional $C^*$-algebra $\mathcal{B}$. Every such algebra has the form $\mathcal{B}\cong\bigoplus_k M_{n_k}(\mathbb{C})$, so taking its self-adjoint part gives $A\cong\bigoplus_k\Herm_{n_k}(\mathbb{C})$.

Conversely, let $A$ be the self-adjoint part of $\mathcal{B}=\bigoplus_k M_{n_k}(\mathbb{C})$. The self-adjoint part of the usual tensor product $\mathcal{B}\otimes\mathcal{B}$ gives a Jordan pair with all positive measurements. Its states are determined by the product measurements, so the pair is locally tomographic.
\end{proof}

\section{A causally agnostic theory without the reverse of a channel}\label{sec:unavailable-reverse}

We take two labelled copies, $0$ and $1$, of finite-dimensional quantum theory.

We allow all quantum channels from copy $0$ to copy $1$, while from copy $1$ to copy $0$ we allow only measure-and-prepare channels. These rules are closed under composition and randomisation with classical records since composing a measure-and-prepare channel with quantum channels leaves it measure-and-prepare. The common sources used in previous part of the SM make every system causally agnostic.

Now let's consider the channel $U$ that transfers a qubit from copy $0$ to copy $1$ without changing its state. We show that the retrodiction requirements force its reverse to be unitary. This will create a contraddiction with the restriction to measure-and-prepare channels for channels from $1$ to $0$.

Suppose that a consistent physical Bayesian retrodiction assignment exists. Fix a normalised full-rank prior $\rho$ and let us call $R=\mathcal{R}_\rho[U]$. Choose a tomographically complete measurement device $M$ on copy $1$, with effects $e_b$. Since $U$ leaves states unchanged, $MU$ is the same measurement device acting on copy $0$. By Step~1 of Theorem~\ref{thm:jordan}, reversing $M$ prepares the weighted states $J_1e_b$, while reversing $MU$ prepares $J_0e_b$, where $J_i=J_{i,\rho}$.

R2 requires that reversing $M$ and then applying $R$ gives the same states as reversing $MU$ directly. Thus $R(J_1e_b)=J_0e_b$. Since the effects $e_b$ span the space, we obtain
\begin{equation*}
R=J_0J_1^{-1},\qquad R^{-1}=J_1J_0^{-1}.
\end{equation*}
The second formula shows that $R^{-1}$ is positive, because both $J_1$ and $J_0^{-1}$ are positive. R1 makes $R$ trace preserving, so its inverse preserves the trace as well. Therefore $R^{-1}$ takes every density matrix to a density matrix and recovers every input state of $R$. A quantum channel with this property must be unitary. No measure-and-prepare channel on a qubit is unitary, so the required reverse is unavailable.

\section{A consistent reversal without a common source generating it}

A consistent reversal does not necessarily come from a common source of the chosen pair. We can show this with an example in complex quantum theory using the product maps of Eq.~\eqref{eq:canonical-products}. We choose $J_\rho=Q_{\sqrt{\rho}}\Theta_\rho$, where $\Theta_\rho$ is the transposition in a chosen eigenbasis of $\rho$ in each matrix block. Equation~\eqref{eq:channel-reverse} then gives completely positive reverses, because $\Theta_\rho\Phi^*\Theta_\sigma$ is completely positive, with $\sigma=\Phi(\rho)$. We can also see that we have R1--R3.

Now take $\rho=I/d$ with $d\geq2$, and choose as its eigenbasis the basis used in the product maps. A source that gives this reversal would have to satisfy
\begin{equation}
	\Tr[(f^T\otimes e)\Omega_\rho]=\frac{1}{d}\Tr(fe^T)
\end{equation}
for every pair of local effects. These equalities leave only one candidate, $\Omega_\rho=F/d$, where $F(v\otimes w)=w\otimes v$. However, $F/d$ has eigenvalue $-1/d$ on antisymmetric vectors, so it is not a physical state. Therefore no common source of this chosen pair gives this particular reversal.

\bibliography{references_sm}